\documentclass[conference,a4paper]{IEEEtran}

\usepackage{amsmath,amssymb,mathtools}
\usepackage{amsthm}
\usepackage{graphicx}
\usepackage{booktabs}
\usepackage{microtype}
\usepackage{cite}
\usepackage[hidelinks]{hyperref}
\hypersetup{
  pdftitle={ZK-PAC Auditing: Learning-Theoretic Guarantees for Zero-Knowledge Model Evaluation},
  pdfkeywords={zero knowledge, PAC verification, statistical learning theory, model evaluation, zero trust, blockchain}
}

\newtheorem{definition}{Definition}
\newtheorem{theorem}{Theorem}
\newtheorem{corollary}{Corollary}
\newtheorem{proposition}{Proposition}

\theoremstyle{definition}
\newtheorem{example}{Example}

\newcommand{\E}{\mathbb{E}}
\newcommand{\Prb}{\mathbb{P}}
\newcommand{\cD}{\mathcal{D}}
\newcommand{\cK}{\mathcal{K}}
\newcommand{\cH}{\mathcal{H}}
\newcommand{\whL}{\widehat L}
\newcommand{\auth}{\mathsf{Auth}}
\newcommand{\acc}{\mathsf{Acc}}

\title{ZK-PAC Auditing: Learning-Theoretic Guarantees for Zero-Knowledge Model Evaluation}

\author{%
\IEEEauthorblockN{Tyler Cody}
\IEEEauthorblockA{University of Virginia\\
tcody@virginia.edu}}

\begin{document}
\maketitle

\begin{abstract}
Zero-knowledge proofs can certify an empirical machine-learning test while hiding both the model and the test data. Cryptographic validity, however, is not population validity. A private model may have been selected after inspecting the hidden test set, and a correctly evaluated dataset may not be an authentic sample from the claimed deployment distribution. We give a source- and selection-aware characterization of zero-knowledge probably approximately correct (ZK-PAC) auditing. Its central quantity is the \emph{selection-transfer risk}: the worst probability that an allowed sample-dependent private witness satisfies the proved empirical predicate but violates its population analogue. We show that this term is both necessary and sufficient, up to cryptographic soundness, completeness, and provenance errors, for any proof that establishes only the empirical relation. For empirical-score loss certificates, unrestricted private selection reduces exactly to one-sided uniform convergence; two-sided evaluation reduces to the Glivenko--Cantelli property. We derive precommitment, finite-description, approximate max-information, and family-wise holdout-reuse bounds, and prove impossibility under unrestricted hidden selection or unauthenticated sampling. Finally, we specify a ledger protocol that enforces commitment order, random test selection, and cumulative disclosure budgets.
\end{abstract}


\section{Introduction}

A zero-knowledge (ZK) model audit can prove that a committed model attains a stated empirical score on committed data without revealing either object. Recent systems support verifiable evaluation of private models and broader audits of private models and data \cite{south2024verifiable,waiwitlikhit2024trustless}. Yet the statement on loss
\begin{equation}
    \whL_S(w)\leq \tau
    \label{eq:empirical-statement}
\end{equation}
is only empirical. It does not, by cryptography alone, imply that the population loss $L_D(w)$ is small. 
First, the dataset may not be an i.i.d.\ sample from the claimed deployment distribution. Second, the private witness $w$ may itself have been selected using the hidden test set. ZK hides this dependence from the verifier; it does not erase it.

In zero-trust systems authorization should not follow from implicit trust in network location or ownership~\cite{nist2020zerotrust}. Thus, a verifier should separately account for (i) correct execution, (ii) witness and data privacy, (iii) sample provenance, and (iv) empirical-to-population transfer. Existing probably approximately correct (PAC) verification asks how interaction with an untrusted prover can reduce a verifier's own sample burden~\cite{goldwasser2021interactive,mutreja2026pac}; recent publicly verifiable certificates study noninteractive validation of statistical algorithms~\cite{ngo2026publicly}. Our setting is complementary: a custodian holds a private audit sample, a model or tested claim may also be private, and a ZK proof establishes an empirical relation over commitments. We formally consider exactly when that private empirical attestation supports a PAC conclusion.

Our main contribution is a tight characterization of when a ZK proof of empirical model performance supports a population-level PAC guarantee.
\begin{itemize}
    \item We define the \emph{selection-transfer risk} $\Gamma_m$, parameterized by the authenticated source and by the allowed channels from a hidden sample to a private witness. We prove a tight composition theorem: false population acceptance is $\Gamma_m$ plus provenance and cryptographic errors, and no complete proof of only the empirical relation can improve this term.
    \item For bounded loss, empirical-score certification under unrestricted private selection is characterized by one-sided uniform convergence. For two-sided score certification, ZK-PAC testability is exactly the Glivenko--Cantelli property, connecting private auditability to classical learnability~\cite{valiant1984learnable,vapnik1971uniform, blumer1989learnability}.
    \item We give useful regimes: precommitment incurs the fixed-hypothesis Hoeffding rate; a selector with at most $b$ bits of conditional description incurs a $2^b$ factor; approximate max-information gives an information-theoretic extension; and a transcript-tree bound controls family-wise error under sequential holdout reuse. We also show sharp failures under unrestricted hidden selection and absent provenance.
\end{itemize}
We then translate the theory into a ledger protocol that enforces assumptions needed by the bound. 

The remainder of the paper is organized as follows. Section~II introduces the source- and selection-aware ZK-PAC audit model and proves the tight statistical--cryptographic composition theorem. Section~III specializes the framework to bounded-loss certificates, characterizes unrestricted hidden selection through uniform convergence, and derives precommitment, description-length, max-information, holdout-reuse, and distribution-shift bounds. Section~IV establishes two impossibility boundaries. Section~V instantiates the theory in a ledger-enforced audit protocol, and Section~VI illustrates the effect of hidden selection numerically. Section~VII discusses related work and limitations, and Section~VIII
concludes the paper.

\section{Source- and Selection-Aware Audits}

Let $D$ be a distribution over examples $Z\in\mathcal Z$, and let a source produce a hidden committed sample $S=(Z_1,\ldots,Z_m)$. The event $\auth$ means that $S\sim D^m$ and that the commitment satisfies the declared source policy, including sample size, uniqueness, and provenance; outside $\auth$ we make no statistical assumption. We assume
\begin{equation}
    \Prb[\neg\auth]\leq \rho.
    \label{eq:rho}
\end{equation}
The parameter $\rho$ is an explicit source-assurance error; it is not supplied by ZK\@.

A private witness $W\in\mathcal W$---for example a model, metric, subgroup, or benchmark claim---is chosen through a selection channel $K(\cdot\mid S)$ from an allowed family $\cK$. The family encodes the audit policy: precommitted models, selection from a finite menu, transcript-mediated adaptation, or unrestricted access to $S$ are different $\cK$'s.

Let $\widehat R(S,W)$ be the empirical predicate proved by the ZK argument and let $R_D(W)$ be the desired population predicate. Commitments bind $S$ and $W$ to the proof relation. The relation may additionally verify signed source metadata, membership proofs, sample indices, and the complete test computation.

The adversary may control the model owner and prover and may choose any channel in $\cK$. The authenticated-source functionality is the only statistical trust anchor; departures from its declared behavior are charged to $\rho$. The proof system is otherwise treated as a black box with soundness error $\kappa$. This separates four resources that are often collapsed under the word ``trust'': source assurance, statistical transfer, computational integrity, and witness privacy. The first three determine false-acceptance risk, whereas zero knowledge protects witness privacy beyond what is intentionally revealed by the public statement.

\begin{definition}[Selection-transfer risk]
For source family $\cD$ and selection family $\cK$, define
\begin{equation}
\Gamma_m(\widehat R,R;\cD,\cK)
=\sup_{\substack{D\in\cD\\K\in\cK}}
\Prb\!\left[\widehat R(S,W)=1\ \wedge\ R_D(W)=0\right],
\label{eq:gamma-general}
\end{equation}
where $S\sim D^m$ and $W\sim K(\cdot\mid S)$.
\end{definition}

\begin{definition}[Source-aware empirical ZK-PAC audit]
Fix $(\cD,\cK,\widehat R,R)$. An $m$-sample protocol is an empirical ZK-PAC audit with population error $\delta$ if it is complete for true empirical relations, relation-sound for $\widehat R$, zero knowledge for its private witness, and
\begin{equation}
\sup_{D\in\cD,K\in\cK}\Prb[\acc\wedge R_D(W)=0]\leq\delta
\label{eq:zkpac-validity}
\end{equation}
whenever the source obeys~\eqref{eq:rho}. It is \emph{empirical-only} when relation soundness establishes $\widehat R$ but contains no independent population test.
\end{definition}

A proof system has completeness error $\chi$ and cryptographic soundness error $\kappa(\lambda)$ at security parameter $\lambda$; we absorb commitment-binding failure into $\kappa$. ZK is the usual simulation requirement~\cite{goldwasser1989knowledge}: aside from the authorized public output and public commitments, the proof reveals no additional information about the witness to the specified adversary class. This privacy property is deliberately separate from $\Gamma_m$.

\begin{example}[Private intrusion-detector audit]
\label{ex:intrusion}
A vendor owns a proprietary intrusion detector $W$, and an enterprise holds a hidden committed sample $S$ of labeled network events from a declared deployment environment $D$. The empirical predicate $\widehat R(S,W)$ states that the committed detector passes the specified test, while $R_D(W)$ states that it satisfies the corresponding population requirement. Source failures, such as invalid labels or an incorrectly sampled telemetry set, are charged to $\rho$; incorrect proof verification is charged to $\kappa$; and zero knowledge protects the detector, records, and other private witness data. The remaining statistical question is whether the allowed dependence of $W$ on $S$ makes $\widehat R(S,W)$ transfer incorrectly to $R_D(W)$.
\end{example}

\begin{theorem}[Tight statistical--cryptographic composition]
\label{thm:composition}
For any relation-sound source-aware audit, the worst-case probability of accepting a false population claim satisfies
\begin{equation}
 \Prb[\acc\wedge R_D(W)=0]
 \leq \rho+\kappa(\lambda)+\Gamma_m.
 \label{eq:uppercomposition}
\end{equation}
Conversely, with an ideal authenticated source, any protocol that accepts every valid empirical relation with error at most $\chi$ has worst-case false-acceptance probability at least $\Gamma_m-\chi$ (up to an arbitrarily small supremum slack).
\end{theorem}

\begin{proof}
For the upper bound, partition on $\auth$. Conditioned on $\auth$ and no argument-soundness failure, acceptance implies $\widehat R(S,W)=1$. A false population claim therefore lies in the event defining $\Gamma_m$. A union bound adds $\rho$ and $\kappa$. For the converse, choose $D$ and $K$ within $\eta$ of the supremum in~\eqref{eq:gamma-general}. Whenever the empirical predicate is true, completeness supplies an accepted proof with probability at least $1-\chi$; on the transfer-failure event its population claim is false. Thus false acceptance is at least $\Gamma_m-\eta-\chi$, and $\eta\downarrow0$.
\end{proof}

The theorem is a characterization rather than merely an upper bound. Subject to an implementable proof relation, the \emph{statistical component} of empirical-only ZK-PAC auditing is consistent under $\cK$ exactly when $\Gamma_m\to0$; end-to-end consistency additionally requires $\rho$, $\kappa$, and $\chi$ to vanish. ZK can alter computation, communication, and privacy, but cannot reduce the authenticated sample size required to make $\Gamma_m$ small.

For an error budget $\delta$, define the empirical-only audit sample complexity
\begin{equation}
m^*_{\cK}(\delta;\widehat R,R)
=\inf\{m:\Gamma_m(\widehat R,R;\cD,\cK)\leq\delta\}.
\label{eq:sample-complexity}
\end{equation}
Theorem~\ref{thm:composition} says that a relation-sound ZK realization using $m^*_{\cK}$ samples obtains end-to-end error at most $\delta+\rho+\kappa$. At every $m$, any complete realization proving only the same empirical fact incurs worst-case error at least $\Gamma_m-\chi$. Thus~\eqref{eq:sample-complexity}, rather than proof size or the number of examples disclosed, is the statistical complexity of ZK-PAC verification in this model.

\begin{corollary}[Backend invariance]
For fixed $(\cD,\cK,\widehat R,R)$, all empirical-only relation-sound ZK realizations have the same statistical sample complexity~\eqref{eq:sample-complexity}, up to their additive source, completeness, and cryptographic errors. Changing the succinct non-interactive argument of knowledge (SNARK), secure multi-party computation (MPC), or commitment backend can change efficiency and privacy assumptions, but not $\Gamma_m$.
\end{corollary}

\section{Loss Certificates and Learnability}

Let $\ell(w,z)\in[0,1]$,
\begin{equation}
L_D(w)=\E_{Z\sim D}[\ell(w,Z)],\qquad
\whL_S(w)=\frac1m\sum_{i=1}^m\ell(w,Z_i).
\end{equation}
For a threshold proof~\eqref{eq:empirical-statement}, false population acceptance is the subset $\{\whL_S(W)\leq\tau,\ L_D(W)>\tau+\epsilon\}$ of a one-sided deviation event. A stronger empirical-score certificate asserts $L_D(W)\leq\whL_S(W)+\epsilon$. Its exact transfer risk is
\begin{equation}
\Gamma_m^+(\epsilon;\cK)
=\sup_{D,K}\Prb[L_D(W)-\whL_S(W)>\epsilon].
\label{eq:gamma-plus}
\end{equation}
Consequently, all bounds on $\Gamma_m^+$ below apply uniformly to threshold audits. We suppress $\cD$ when it is the set of all distributions.

\subsection{Unrestricted selection and uniform convergence}
Let $\cK_{\cH}$ contain all measurable selectors whose output lies in a hypothesis class $\cH$.

\begin{theorem}[Learnability characterization]
\label{thm:ugc}
Under standard measurability assumptions,
\begin{equation}
\Gamma_m^+(\epsilon;\cK_{\cH})
=\sup_D\Prb\!\left[
\sup_{h\in\cH}\bigl(L_D(h)-\whL_S(h)\bigr)>\epsilon
\right].
\label{eq:onesided-ugc}
\end{equation}
Hence empirical-score upper certificates are distribution-free ZK-PAC testable under unrestricted hidden selection iff the loss class is one-sided Glivenko--Cantelli; this condition is sufficient uniformly over all threshold certificates. If score quality is two-sided, replacing the deviation in~\eqref{eq:gamma-plus} by $|L_D(W)-\whL_S(W)|$ gives the ordinary uniform Glivenko--Cantelli condition. For binary-valued classes, this two-sided condition is equivalent to finite VC dimension~\cite{vapnik1971uniform}.
\end{theorem}

\begin{proof}
Every selector's deviation is at most the displayed supremum, proving ``$\leq$.'' Conversely, on every sample where the supremum exceeds $\epsilon$, a measurable near-maximizing selector chooses a witness with deviation exceeding $\epsilon$ minus an arbitrary slack. Taking the supremum over selectors and then the slack to zero gives equality. The remaining claims are the definitions of one- and two-sided uniform Glivenko--Cantelli classes and the classical VC characterization.
\end{proof}

Thus a hidden model chosen after examining the audit set pays the complexity of its selectable class even if the verifier learns only a bit. For binary loss and VC dimension $d$, standard VC bounds give~\cite{blumer1989learnability}
\begin{equation}
 m=\widetilde O\!\left(\frac{d+\ln(1/\delta)}{\epsilon^2}\right).
 \label{eq:vc-rate}
\end{equation}
For one-sided threshold audits finite VC dimension remains sufficient; the exact condition is~\eqref{eq:onesided-ugc}.

\begin{example}[Hidden selection in the intrusion audit]
\label{ex:intrusion-selection}
Continuing Example~\ref{ex:intrusion}, let $\cH$ be the class of detectors that the vendor may return after inspecting $S$, and let $\ell$ be the detector's bounded classification loss. If the vendor may select any $W\in\cH$ after seeing the audit events, then Theorem~\ref{thm:ugc} shows that the relevant failure probability is the one-sided uniform deviation over $\cH$. This remains true even when the public ZK output contains only a pass/fail bit: hiding the selected detector does not reduce the complexity of the class from which it was selected.
\end{example}

\subsection{Precommitment, description length, and max-information}
Define the fixed-witness tail
\begin{equation}
p_m(\epsilon)=\sup_{D,w}\Prb[L_D(w)-\whL_S(w)>\epsilon].
\end{equation}
For bounded loss, Hoeffding's inequality gives $p_m(\epsilon)\leq e^{-2m\epsilon^2}$~\cite{hoeffding1963probability}.

\begin{proposition}[Selection-aware bounds]
\label{prop:selection}
Suppose $W=A(S,U)$, where $U$ is independent of $S$, and for each $u$ the conditional range $\{A(s,u):s\in\mathcal Z^m\}$ has size at most $M$. Then
\begin{equation}
\Gamma_m^+(\epsilon;\cK)\leq M p_m(\epsilon)
\leq M e^{-2m\epsilon^2}.
\label{eq:finite-range}
\end{equation}
In particular, precommitment has $M=1$. If the final witness is selected only through a $b$-bit data-dependent transcript, then $M\leq2^b$ and it suffices that
\begin{equation}
 m\geq\frac{b\ln2+\ln(1/\delta)}{2\epsilon^2}.
 \label{eq:budget}
\end{equation}
More generally, if the $\beta$-approximate max-information between $S$ and $W$ is at most $k$ bits, then
\begin{equation}
\Gamma_m^+(\epsilon;\cK)\leq2^k p_m(\epsilon)+\beta.
\label{eq:maxinfo}
\end{equation}
\end{proposition}

\begin{proof}
Condition on $U=u$ and union-bound the fixed-witness event over at most $M$ possible outputs, then average over $U$. A $b$-bit transcript has at most $2^b$ values. Equation~\eqref{eq:budget} follows from Hoeffding. Equation~\eqref{eq:maxinfo} is the defining event-transfer inequality of approximate max-information applied to the deviation event; see~\cite{dwork2015generalization}.
\end{proof}

\begin{corollary}[Lifetime holdout reuse]
\label{cor:lifetime}
Suppose the same sample is used for $q$ sequential audits. At round $t$, $W_t$ is selected from independent randomness and the preceding authorized outputs, each drawn from an alphabet of size at most $2^\ell$. Then
\begin{equation}
\Prb\!\left[\exists t\leq q:\ L_D(W_t)-\whL_S(W_t)>\epsilon\right]
\leq N_{q,\ell}p_m(\epsilon),
\label{eq:lifetime}
\end{equation}
where $N_{q,\ell}=\sum_{j=0}^{q-1}2^{j\ell}$; hence $N_{q,\ell}<2^{q\ell}$ for $\ell\geq1$.
\end{corollary}

\begin{proof}
For fixed independent randomness, the transcript tree has at most $2^{(t-1)\ell}$ nodes, and therefore possible queried witnesses, at round $t$. Union-bound the fixed-witness deviation event over every node of every round and sum the geometric series. This is a family-wise guarantee over all released certificates, not only the final selected model.
\end{proof}

The quantity $b$ is \emph{selection information}, not a count of raw examples or proof bits. A computationally ZK proof may be long yet simulatable from its public statement. Conversely, a prover who directly sees $S$ can select a highly dependent private witness while releasing one pass/fail bit. Computational ZK therefore does not by itself upper-bound the information-theoretic dependence $I(S;W)$.

Here $I_\infty^\beta(S;W)\leq k$ means that every measurable event under the joint law of $(S,W)$ has probability at most $2^k$ times its probability under the product of the marginals, plus $\beta$~\cite{dwork2015generalization}. This control covers stable randomized selectors. Finite output range yields approximate max-information only after an additional failure slack; Proposition~\ref{prop:selection} retains the sharper direct union bound when the conditional range is known.

\begin{example}[Precommitment and reuse in the intrusion audit]
\label{ex:intrusion-reuse}
Continuing Example~\ref{ex:intrusion}, if the vendor commits to the detector before the enterprise selects the audit events, then $M=1$ and the fixed-witness Hoeffding rate applies. If the enterprise instead reuses the hidden sample while releasing pass/fail results for revised detectors, those authorized outputs form a sample-dependent channel through which later detectors may be selected. Corollary~\ref{cor:lifetime} bounds the resulting family-wise risk, provided the vendor has no additional access to $S$. The ledger protocol in Section~V records the commitment order and meters this cumulative output budget.
\end{example}

\begin{table}[t]
\caption{Selection policies and statistical consequences.}
\label{tab:regimes}
\centering
\footnotesize
\begin{tabular}{@{}p{0.20\columnwidth}p{0.35\columnwidth}p{0.34\columnwidth}@{}}
\toprule
Policy & Transfer guarantee & Enforceable evidence \\
\midrule
Fixed $W$ & $e^{-2m\epsilon^2}$ & Model commitment precedes sample draw \\
$b$-bit selector & $2^b e^{-2m\epsilon^2}$ & Logged outputs and global bit budget \\
$W\in\cH$ & One-sided uniform convergence of $\ell\circ\cH$ & Declared selectable class or circuit \\
Any $W(S)$ & Can equal $1$ & No empirical-only remedy \\
\bottomrule
\end{tabular}
\end{table}

\subsection{Authenticated source versus deployment target}
Authenticity and representativeness are distinct. Suppose the source honestly samples $S\sim Q^m$ but the desired population is $D$. Define the one-sided audit discrepancy
\begin{equation}
\Delta_{\mathcal W}(D,Q)
=\max\!\left\{0,\sup_{w\in\mathcal W}\bigl(L_D(w)-L_Q(w)\bigr)\right\}.
\label{eq:shift}
\end{equation}
This quantity may be bounded from domain knowledge, covariate-shift assumptions, or a separate authenticated monitor; without such information it can be one.

In Example~\ref{ex:intrusion}, $Q$ may represent telemetry collected
during the authenticated audit window, while $D$ represents the later
deployment environment. A valid source signature supports the claim
that $S\sim Q^m$; it does not establish that $Q=D$.

\begin{corollary}[Shift-aware certificate]
\label{cor:shift}
If an accepted proof establishes $\whL_S(W)\leq\tau$ on $S\sim Q^m$, then
\begin{multline}
\Prb\!\left[\acc\ \wedge\
L_D(W)>\tau+\epsilon+\Delta_{\mathcal W}(D,Q)\right]\\
\leq \rho+\kappa+\Gamma_{m,Q}^+(\epsilon;\cK),
\label{eq:shift-certificate}
\end{multline}
where $\Gamma_{m,Q}^+$ is~\eqref{eq:gamma-plus} with samples from $Q$.
\end{corollary}

\begin{proof}
For every $w$,~\eqref{eq:shift} gives $L_D(w)\leq L_Q(w)+\Delta_{\mathcal W}(D,Q)$. The claimed bad event therefore implies $L_Q(W)-\whL_S(W)>\epsilon$ unless provenance or proof soundness fails. Apply Theorem~\ref{thm:composition}.
\end{proof}

The shift term makes clear why recording a dataset's origin is useful but insufficient. A valid source signature can reduce $\rho$; it does not determine $\Delta_{\mathcal W}(D,Q)$.

\section{Two Impossibility Boundaries}
\subsection{Unrestricted hidden selection}
Consider $X\sim\mathrm{Unif}[0,1]$ with label $Y=0$. For every finite $A\subset[0,1]$, let $h_A(x)=0$ for $x\in A$ and $h_A(x)=1$ otherwise. After observing $S=(X_1,\ldots,X_m)$, choose $W=h_{\{X_1,\ldots,X_m\}}$.

\begin{proposition}
For every finite $m$, the selected model has $\whL_S(W)=0$ and $L_D(W)=1$ almost surely. Hence $\Gamma_m^+(\epsilon)=1$ for every $0<\epsilon<1$, even when the ZK proof reveals only an acceptance bit.
\end{proposition}

Not a cryptographic failure, but rather a statistical one. The proof can be perfectly sound and perfectly zero knowledge while certifying a perfectly overfit private witness.

\subsection{No authenticated source}
Suppose the prover controls every alleged test example and the verifier receives no authenticated observation depending on the target distribution. Choose distributions $D_0,D_1$ whose sets of valid outputs are disjoint. A transcript accepted by completeness for $D_0$ can be generated under $D_1$, because the verifier's view has no independently sourced dependence on which world is real. Soundness for $D_1$ then fails. Thus no nontrivial distribution-free population certificate is possible without a sampling or provenance functionality. Commitments prove consistency with chosen data, not that the data came from $D$.

\section{A Ledger-Enforced ZK-PAC Audit}
The theory identifies what a blockchain can usefully enforce. We propose the following protocol skeleton.

Let the public statement be $x=(C_P,C_W,r,m,\tau,\text{policy})$ and the private witness contain the selected records $S$, model $W$, Merkle paths $\pi_S$, the model opening $o_W$, and source attestations. The ZK relation is
\begin{multline}
R_{\mathrm{audit}}(x;S,W,\pi_S,o_W)=1\quad\Longleftrightarrow\\
\mathsf{Member}(C_P,S,\pi_S)\\
\wedge\mathsf{Open}(C_W,W,o_W)\\
\wedge\mathsf{SourceOK}(S,\pi_S,\text{policy})\\
\wedge\mathsf{IndicesOK}(\pi_S,r,m)
\wedge\whL_S(W)\leq\tau.
\label{eq:audit-relation}
\end{multline}
All application-specific inference, metric, quantization, and range checks are part of the final conjunct, not off-chain promises.

\textbf{Step 1: Register the source.} Data providers commit a pool with a Merkle root $C_P$ and signed provenance metadata. The audit policy specifies the target population, admissible collection window, labels, and the source-assurance parameter $\rho$.

\textbf{Step 2: Precommit the audit.} The model owner posts a binding model commitment $C_W$, loss function, threshold $\tau$, sample size $m$, and tolerated $(\epsilon,\delta)$ before test indices are known.

\textbf{Step 3: Select the sample.} A post-commitment randomness beacon derives $m$ distinct, value-independent indices. The corresponding records remain private to a custodian or secure-computation committee. If the committed pool was collected i.i.d.\ from $Q$, this selection is $Q^m$ unconditionally; a fixed finite-population policy can instead use a without-replacement tail bound~\cite{hoeffding1963probability}.

\textbf{Step 4: Prove the relation.} A ZK argument proves membership under $C_P$, an opening of $C_W$, valid source signatures and Merkle paths, distinct beacon-derived indices, correct inference and loss arithmetic, and~\eqref{eq:empirical-statement}. The public statement need expose only pass/fail and policy identifiers.

\textbf{Step 5: Enforce state.} A smart contract verifies the proof and records
$\left(C_P,C_W,\tau,m,\epsilon,\delta,r,\text{result}\right)$. It enforces
\begin{equation}
 C_P,\ C_W,\ \text{audit specification}
 \prec r_{\mathrm{beacon}}\prec\text{proof},
 \label{eq:order}
\end{equation}
prevents equivocation, and either marks a sample epoch as spent or meters cumulative selection feedback. For $q$ rounds releasing at most $\ell$ semantic bits each, the contract can enforce the conservative family-wise rule $2^{q\ell}e^{-2m\epsilon^2}\leq\delta$, which follows from Corollary~\ref{cor:lifetime};~\eqref{eq:budget} is the equivalent simple bit-budget form.

Under noncollusion and source assumptions captured by $\rho$, ordering~\eqref{eq:order} places the model in the $M=1$ regime for that audit. The ledger cannot establish that labels are true or that collection is representative; signatures, decentralized sampling, and governance can only make the provenance assumption auditable. Likewise, reusing a sample after exposing it to the model owner returns the system to a larger selection class unless fresh data or a reusable-holdout mechanism is used.

For Example~\ref{ex:intrusion}, $C_P$ commits the enterprise's authenticated telemetry pool, $C_W$ commits the vendor's detector, and the beacon selects the private audit events only after the detector commitment is fixed.

\begin{proposition}[Ledger-level certificate]
\label{prop:ledger}
Suppose the registered pool yields an authenticated sample from $Q$, the model commitment is posted before beacon selection, and the owner receives no sample-dependent side channel before committing. Then an accepted record satisfies
\begin{multline}
\Prb\!\left[\acc\ \wedge\
L_D(W)>\tau+\epsilon+\Delta_{\mathcal W}(D,Q)\right]\\
\leq \rho+\kappa+e^{-2m\epsilon^2}.
\label{eq:ledger-guarantee}
\end{multline}
If prior authorized outputs permit selection among at most $2^b$ conditionally possible committed models, replace the final term by $2^b e^{-2m\epsilon^2}$.
\end{proposition}

\begin{proof}
Binding and ordering make $W$ independent of the beacon-selected sample, giving $M=1$ in Proposition~\ref{prop:selection}; a $b$-bit selection transcript gives $M\leq2^b$. Apply Corollary~\ref{cor:shift} and charge source or cryptographic failure to $\rho$ and $\kappa$.
\end{proof}

The proposition also provides failure attribution. A forged opening, altered model, omitted record, or incorrect loss computation is a cryptographic event charged to $\kappa$. Duplicate or non-beacon indices are rejected by~\eqref{eq:audit-relation}. A biased but correctly committed pool is instead a source or shift failure, represented by $\rho$ or $\Delta_{\mathcal W}(D,Q)$. Model tuning from released audit outcomes enlarges $b$ or, more generally, the selection family $\cK$. Collusion that exposes the hidden pool before model commitment likewise invalidates the $M=1$ premise; it must be prevented operationally or charged to the source-assurance model. Finally, ZK addresses what the transcript reveals, but does not repair any of these integrity or statistical failures.

The contract can calculate concrete admission rules. For example, with $\epsilon=0.05$ and statistical error $\delta=0.05$,~\eqref{eq:budget} requires $m\geq600$ for a fresh precommitted audit, $m\geq1709$ after eight bits of selection feedback, and $m\geq2540$ after fourteen bits. This turns a qualitative ``do not reuse the holdout'' rule into an auditable, policy-dependent resource budget.

\section{Numerical Illustration}
We isolate the effect of hidden selection. Each audit example is a vector $(B_1,\ldots,B_M)$ whose coordinates are independent $\mathrm{Bernoulli}(p)$ losses with $p=0.25$. Thus all $M=2^b$ candidates are evaluated on the same $m=1000$ sample indices, while their empirical losses are independent. A selector returns the model with the smallest empirical loss; the certificate passes at $\tau=0.20$. Every candidate violates the target population threshold $L_D(w)\leq\tau$ by $0.05$.

\begin{figure}[t]
    \centering
    \includegraphics[width=\columnwidth]{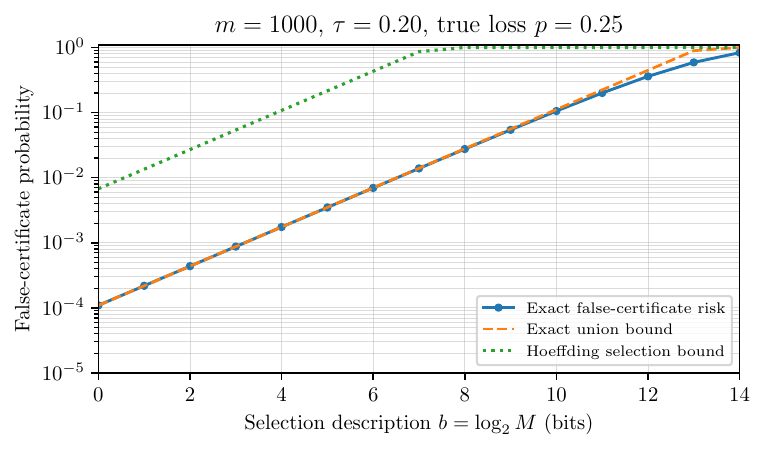}
    \caption{False population certificates versus conditional model-selection description. All candidates have true loss $0.25$ and pass at empirical loss $0.20$ on $m=1000$ tests.}
    \label{fig:selection}
\end{figure}

For one fixed model,
\begin{equation}
q=\Prb[\mathrm{Binom}(1000,0.25)\leq200]
 =1.0898\times10^{-4}.
\end{equation}
Independence across candidates gives exact false-certificate risk
\begin{equation}
    1-(1-q)^M,
    \label{eq:exact-experiment}
\end{equation}
while the same finite-range union argument combined with Hoeffding's inequality gives $\min\{1,2^b e^{-5}\}$. Figure~\ref{fig:selection} compares~\eqref{eq:exact-experiment}, the exact union bound, and the distribution-free Hoeffding bound. At $b=14$, the exact risk is $0.8323$: hiding all test records and releasing only the selected certificate does not prevent severe test-set overfitting. The accompanying Python script reproduces the CSV and vector figure.

\section{Related Work and Limitations}
PAC verification uses an untrusted prover to reduce an efficient verifier's burden on samples from an unknown distribution~\cite{goldwasser2021interactive}; later work extends the model to statistical algorithms and proves upper and lower bounds~\cite{mutreja2026pac}. Ngo and Kim give noninteractive, publicly verifiable certificates for adaptive statistical-query algorithms and user-specific distributions~\cite{ngo2026publicly}. These works study verifier-aided statistical computation; we study the population meaning of a ZK proof over a private, source-committed holdout and a sample-dependent private witness.

ZKML systems certify inference or audit computation while protecting models and data~\cite{south2024verifiable,waiwitlikhit2024trustless}. Arc cryptographically binds private training, inference, and auditing phases~\cite{lycklama2024holding}, while ZKMLOps operationalizes ZK evidence across an AI audit lifecycle~\cite{scaramuzza2025show}. These systems establish private computation and artifact consistency, whereas our concern is when the resulting empirical predicate has population meaning. Tan et al. use ZK to certify a directional sharpness, a proxy intended to indicate generalization rather than certify it directly~\cite{tan2026directional}. Our proof-system-agnostic quantity $\Gamma_m$ characterizes that transfer step. Adaptive-data-analysis research controls holdout reuse through description length, stability, differential privacy, and max-information~\cite{dwork2015generalization}. Here, Proposition~\ref{prop:selection} and Corollary~\ref{cor:lifetime} separate authorized output leakage from hidden witness dependence. Gur et al. show that, without a doubly efficient requirement, interactive PAC verification can become trivial \cite{gur2024power}. We instead fix the empirical relation and parameterize its source and selection policy.

Our statistical guarantees are information-theoretic, whereas practical ZK instantiations provide computational security. ZK protects witness privacy but does not itself establish generalization, and the ledger enforces audit conditions but does not eliminate distribution shift. Extensions include polynomial-time selectors, dependent samples, privacy budgets, and concrete proving costs.

\section{Conclusion}
ZK does not mean zero dependence. For private empirical model audits, the obstacle to a PAC interpretation is the probability that an allowed sample-dependent witness transfers incorrectly from the authenticated audit sample to its population. This paper offers a selection-transfer risk that yields a tight characterization, recovers classical uniform-convergence constraints under unrestricted selection, and suggests two requirements: control the model's dependence on the test set and authenticate the statistical source.

\bibliographystyle{IEEEtran}
\bibliography{references}

\end{document}